\documentclass[aps,prc,twocolumn,amsmath,amssymb,superscriptaddress,nofootinbib,floatfix]{revtex4-2}

\usepackage{bm}
\usepackage{dcolumn}
\usepackage{amsfonts}
\usepackage{amsthm}
\usepackage{amsmath}
\usepackage{bbold}
\usepackage{color}
\usepackage{braket}
\usepackage{hyperref}
\usepackage{graphicx}
\usepackage{siunitx}

\usepackage{orcidlink}
\usepackage{hyperref}
\hypersetup{
    colorlinks = true,
    citecolor  = blue,
    linkcolor  = blue,
    urlcolor  = blue
}

\newcommand{\magicint}{1.8/2.0 (EM)}
\newcommand{\deltago}{$\Delta$NNLO$_\text{GO}$\,(394)}
\newcommand{\emarthuis}{1.8/2.0\,(EM7.5)}

\newcommand{\Xm}[1]{\ensuremath{#1_\text{max}}}

\begin{document}

\title{
Ab initio sum rules in neutron-rich nuclei: \\
Isospin dependence of the isoscalar monopole response
}

\author{A.~Porro~\orcidlink{0000-0001-9828-546X}}
\email{andrea.porro@cea.fr}
\affiliation{CEA, DAM, DIF, 91297 Arpajon, France}
\affiliation{Université Paris-Saclay, CEA, Laboratoire Matière en Conditions Extrêmes, 91680, Bruyères-le-Châtel, France}
\affiliation{Technische Universit\"at Darmstadt, Department of Physics, 64289 Darmstadt, Germany}
\affiliation{ExtreMe Matter Institute EMMI, GSI Helmholtzzentrum f\"ur Schwerionenforschung GmbH, 64291 Darmstadt, Germany}

\author{A.~Schwenk~\orcidlink{0000-0001-8027-4076}}
\affiliation{Technische Universit\"at Darmstadt, Department of Physics, 64289 Darmstadt, Germany}
\affiliation{ExtreMe Matter Institute EMMI, GSI Helmholtzzentrum f\"ur Schwerionenforschung GmbH, 64291 Darmstadt, Germany}
\affiliation{Max-Planck-Institut f\"ur Kernphysik, Saupfercheckweg 1, 69117 Heidelberg, Germany}

\author{A.~Tichai~\orcidlink{0000-0002-0618-0685}}
\affiliation{Technische Universit\"at Darmstadt, Department of Physics, 64289 Darmstadt, Germany}
\affiliation{ExtreMe Matter Institute EMMI, GSI Helmholtzzentrum f\"ur Schwerionenforschung GmbH, 64291 Darmstadt, Germany}
\affiliation{Max-Planck-Institut f\"ur Kernphysik, Saupfercheckweg 1, 69117 Heidelberg, Germany}

\begin{abstract}
We study the isoscalar monopole response in finite nuclei with the \emph{ab initio} in-medium similarity renormalization group by calculating energy-weighted moments of the response function through ground-state expectation values. This provides efficient access to compressional properties of the nucleus, while systematically incorporating many-body correlations beyond the mean-field level.
The calculated moments are used to extract finite-nucleus incompressibility properties and to constrain isospin-dependent terms in the leptodermous expansion. We analyze systematic trends along isotopic chains using different chiral two- and three-nucleon interactions.
The resulting values of the infinite symmetric matter incompressibility $K_\infty$ are consistent with recent nuclear matter calculations, while its isospin dependence $K_\tau$ shows a stronger dependence on the interaction and on fitting uncertainties. Correlation analyses reveal intrinsic degeneracies in the leptodermous expansion when constrained by finite-nucleus results, highlighting the challenges of extracting independent coefficients from such an approach.
\end{abstract}

\maketitle

\section{Introduction}

The study of nuclear compressional properties is central to understanding the equation of state (EOS) of nuclear matter, with direct implications for astrophysical phenomena such as neutron star structure, core-collapse supernovae, and neutron-star mergers~\cite{Lattimer:2000kb,Janka:2006fh,Yasin:2018ckc,Lattimer:2021emm,Janka:2022krt,Jacobi:2023olu,Ricigliano:2024lwf,Jost:2026wcd}. In particular, the nuclear incompressibility, which governs the stiffness of the EOS around saturation density, affects neutron-star radii and dense-matter dynamics.
Experimentally, information on the incompressibility is mainly obtained from the isoscalar giant monopole resonance (ISGMR), or nuclear breathing mode~\cite{Blaizot1980,Roca-Maza18a,Garg18a,Harakeh01a}. The centroid energy of the monopole response is directly linked to the incompressibility of finite nuclei, providing a connection between finite systems and nuclear matter.  This motivates efforts to constrain the infinite symmetric matter incompressibility $K_\infty$ from finite-nucleus data.

A microscopic description of nuclear response functions, and of the ISGMR in particular, has a long history in nuclear theory. While traditional approaches rely on phenomenological energy density functionals~\cite{Ring1980_ManyBodyBook,Blaizot1980,Treiner81a,Nayak90a,Bortignon98a,Harakeh01a,Bender03a,Sagawa07a,Pearson10a,Niksic11a,Nakatsukasa16a,Garg18a,schunck2019,Colo22a}, \emph{ab initio} many-body methods enable calculations based on chiral effective field theory interactions and currents~\cite{epelbaum2009,machleidt2011,hammer2020,Krebs20a}, combined with systematic control over theoretical uncertainties.
To date, a variety of \emph{ab initio} approaches have been developed to describe nuclear response functions, enabling systematic access to correlations beyond the mean-field level. These developments consistently emphasize the importance of a unified treatment of ground-state correlations and excited-state dynamics~\cite{Miorelli16a,Parzuchowski16a,Papakonstantinou17a,Raimondi18a,Raimondi18b,Wu18a,Hu20a,Frosini21a,Frosini21b,Frosini21c,Beaujeault-Taudiere22a,Porro24a,Porro24b,Porro24c,Porro24d,bonaiti2025,Marino2025openshell,Porro26b}.
One key advantage in the study of response functions is that energy-weighted moments can be expressed as ground-state expectation values of commutator operators~\cite{Bohigas79a,Lipparini89,Orlandini91a}. This avoids an explicit construction of the excited-state spectrum, while retaining access to integral properties of the response. In particular, low-order moments can be efficiently computed from the ground state alone, providing a direct link between structure methods and dynamical observables~\cite{Johnson15a,LuJohnson2018,Johnson20a,Xie25a,Porro25a,Porro26a}.

While $K_\infty$ provides a leading characterization of the EOS, a complete description of finite-nucleus compressional properties requires additional leptodermous coefficients~\cite{Blaizot1980}, including surface, Coulomb, and isospin-dependent terms ($K_\text{surf}$, $K_\text{Coul}$, $K_\tau$). These encode finite-size effects, Coulomb polarization, and isospin asymmetry, providing complementary information not offered by $K_\infty$ alone and thus provide a more detailed probe of nuclear interactions in finite systems.

In this work, we explore these compressional properties by computing moments of the isoscalar monopole response with the \emph{ab initio} in-medium similarity renormalization group (IMSRG)~\cite{Tsukiyama10a,Hergert15a}, extending previous developments in this direction~\cite{Porro26a}. This allows us to extract compressional properties of finite nuclei from the ground state while consistently including many-body correlations beyond mean-field approximations. Beyond constraints on $K_\infty$, we analyze the full set of leptodermous coefficients to assess the interplay between bulk and finite-size effects and the sensitivity to different nuclear interactions.
The simultaneous study of $K_\infty$, $K_\text{surf}$, $K_\text{Coul}$, and $K_\tau$ provides a more detailed diagnostic of nuclear interactions than analyses restricted to nuclear matter properties alone, offering insight into the structure and predictive power of modern nuclear forces.

This work is organized as follows. In Sec.~\ref{sec:theory}, we introduce nuclear response functions, their moments, and their evaluation using the IMSRG framework. Section~\ref{sec:results} presents our results and further assesses theoretical uncertainties. In Sec.~\ref{sec:fit} we employ a two-step fitting strategy of the leptodermous coefficients and compare to recent nuclear matter calculations using the same interactions. Finally, we conclude and give an outlook for future developments in Sec.~\ref{sec:conclusions}.

\section{Theoretical framework}
\label{sec:theory}

\subsection{Nuclear response and its moments}

In the following, we consider the nuclear Hamiltonian
\begin{equation}
\label{eq:Hamiltonian}
    H=T-T_{\text{CM}}+V_{\text{NN}}+V_{\text{3N}} \,,
\end{equation}
where $T$ denotes the total kinetic energy, $T_{\text{CM}}$ is the center-of-mass (CM) kinetic energy, while $V_{\text{NN}}$ and $V_{\text{3N}}$ represent the nucleon-nucleon (NN) and three-nucleon (3N) interactions, respectively. 
For a given Hermitian operator $Q$, the corresponding strength (or spectral) function is defined as
\begin{equation}
\label{eq:strength}
    S(Q,E)\equiv\sum_{\nu}|\langle\Psi_\nu|Q|\Psi_0\rangle|^2\delta(E_\nu-E_0-E)\,,
\end{equation}
where $\{\ket{\Psi_\nu}\}$ is a complete set of eigenstates of the stationary Schr\"odinger equation and $\nu=0$ is the ground state.
Equation~\eqref{eq:strength} provides a description of the linear response of the nucleus to the external perturbation generated by $Q$.
The moments of the strength function are defined as energy-weighted sums of the transition strengths appearing in Eq.~\eqref{eq:strength},
\begin{align}
\label{eq:mom_sum}
    m_k(Q)&\equiv\int_0^\infty E^k \, S(Q,E) \, dE \,, \nonumber\\
    &=\sum_{\nu}(E_\nu-E_0)^k|\langle\Psi_\nu|Q|\Psi_0\rangle|^2\,.
\end{align}
Whenever the operator $Q$ possesses a finite ground-state expectation value, the elastic component of the strength is removed by substituting $Q$ with $Q-\braket{\Psi_0|Q|\Psi_0}$.
The direct evaluation of Eq.~\eqref{eq:mom_sum} formally requires complete knowledge of the spectrum of $H$, including all bound and continuum excited states $\ket{\Psi_\nu}$. In the present work, moments are alternatively computed using a different strategy, only involving ground-state expectation values
\begin{equation}
    m_k(Q)=\braket{\Psi_0|M_k(Q)|\Psi_0}\,,
\end{equation}
where the operator $M_k(Q)$, commonly referred to as the \emph{moment operator}, is defined by
\begin{equation}
    M_k(Q)\equiv Q^\dagger[\underbrace{{H},...[{H},[{H}}_{\text{$k$ times}},{Q}]]...]\,.
\end{equation}
This operator consists of a $k$-fold nested commutator involving the full nuclear Hamiltonian~\cite{Bohigas79a,Lipparini89,Orlandini91a}.
For the lowest non-negative values of $k$, the corresponding moment operators are given, for hermitian $Q$'s, by
\begin{subequations}
\label{eq:moms_op}
    \begin{align}
        M_0(Q)&= Q^2\,,\label{eq:m0_op}\\
        M_1(Q)&=\frac{1}{2}[Q,[H,Q]]\label{eq:double_comm}\,.
    \end{align}
\end{subequations}
For negative values of $k$, however, one must introduce the inverse of the commutator operation, which generally requires explicit knowledge of the exact spectrum of $H$. Alternatively, the connection between negative moments and polarizabilities can be employed. Using first-order perturbation theory, through the dielectric theorem~\cite{Bohigas79a,Lipparini89,Capelli09a}, one obtains
\begin{align}
\label{eq:pols}
    m_{-1}(Q)&=-\frac{1}{2}\frac{\partial}{\partial\lambda}\mathcal{Q}_\lambda\Big|_{\lambda=0}\,,
\end{align}
where $\mathcal{Q}_\lambda \equiv\braket{\Psi(\lambda)|Q|\Psi(\lambda)}\,$ and $\ket{\Psi(\lambda)}$ denotes the solution of the perturbed Schr\"odinger equation with $H_\lambda = H + \lambda \, Q$.
Therefore, the moment $m_{-1}(Q)$ can be calculated by extracting the numerical derivative.

\begin{figure*}[t!]
    \centering
    \includegraphics[width=0.9\linewidth]{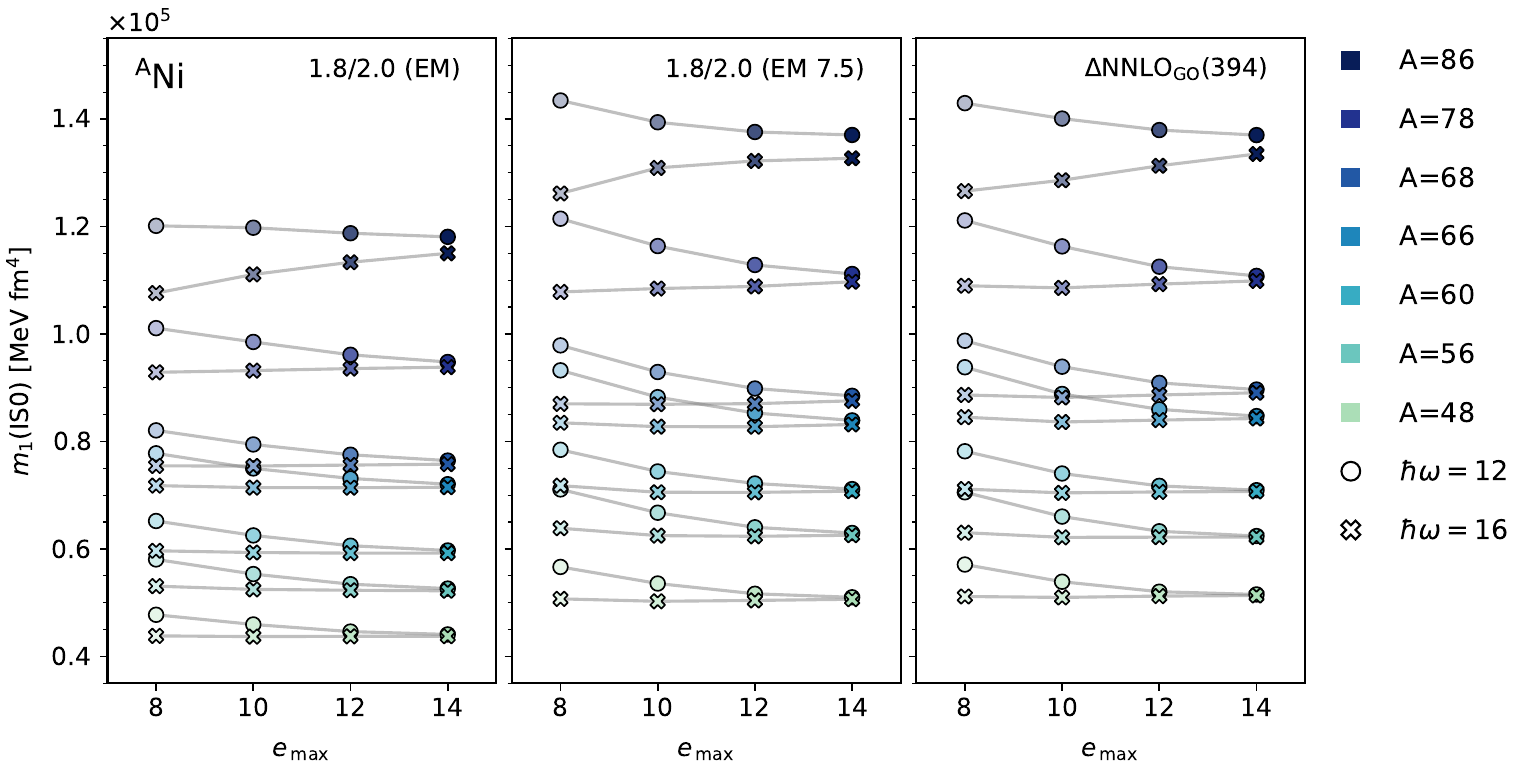}
    \caption{Values for $m_{1}$ for the IS0 response of closed-shell nickel isotopes (large mass number $A$ leads to larger $m_1$) for the \magicint{} (left panel), \emarthuis{}~(central panel) and \deltago{} (right panel) interactions, for different HO frequencies $\hbar\omega=12-16$\,MeV and model-space sizes \Xm{e}.}
    \label{fig:m1_Ni}
\end{figure*}

\subsection{Many-body framework}
\label{sec:imsrg}

Within the IMSRG framework~\cite{Tsukiyama10a,Hergert15a}, the starting Hamiltonian is subject to a continuous unitary transformation $U(s)$, which depends on the flow parameter~$s$, 
\begin{equation}
    H(s)=U(s)H(0)U^\dagger(s) \,.
\end{equation}
For the closed-shell IMSRG, the transformation aims to decouple $n$-particle-$n$-hole ($n$p-$n$h) excitations from a chosen many-body reference state $|\Phi_0 \rangle$. 
In practice, the evolution is expressed as a first-order differential equation involving the commutator of many-body operators,
\begin{equation}
    \frac{dH(s)}{ds}=[\eta(s),H(s)]\,,
\end{equation}
where $\eta(s)$ denotes the anti-Hermitian generator of the flow.
The many-body reference state $\ket{\Phi_0}$ is chosen as a spherical Hartree-Fock (HF) Slater determinant. Subsequently, all operators are normal ordered with respect to $\ket{\Phi_0}$, such that the zero-body part of the initial Hamiltonian corresponds to the expectation value $\braket{\Phi_0|H(0)|\Phi_0}$. During the IMSRG flow, couplings between $\ket{\Phi_0}$ and its associated $n$p-$n$h excitations are progressively eliminated. In the absence of truncations, the zero-body component converges to the exact ground-state energy in the limit of infinite flow parameter,
\begin{equation}
    \lim_{s\to\infty} \braket{\Phi_0|H(s)|\Phi_0}=E_0\,.
\end{equation}

In this work, we employ the Magnus formulation of the IMSRG approach~\cite{Morris15a}, where the unitary operator is parameterized through an exponential ansatz
\begin{equation}
    U(s)=e^{\Omega(s)} \,.
\end{equation}
This formulation preserves unitarity explicitly, even when approximations are introduced through truncations. In the present implementation, all commutators are truncated at the normal-ordered two-body level, leading to the IMSRG(2) approximation~\cite{Tsukiyama10a,Hergert15a}. 
Within the Magnus framework, the IMSRG-evolved operators $O$ are obtained through the similarity transformation $O(s) =e^{\Omega(s)} O e^{-\Omega(s)}$.
As the same transformation is applied to the moment operators from Eqs.~\eqref{eq:moms_op}, moments of the response are given by
\begin{equation}
    \label{eq:used_mom_def}
        m_k(Q,s)=\braket{\Phi_0|e^{\Omega(s)}M_k(Q)e^{-\Omega(s)}|\Phi_0}\,.
\end{equation}
Finally, our results have been obtained using the \texttt{IMSRG++} code~\cite{Stroberg2024_IMSRGGit}. 

\section{Results in Nickel and Tin isotopes}
\label{sec:results}

\subsection{Computational setup}

In the present study, the nuclear response is investigated using three different chiral Hamiltonians that include both NN and 3N interactions: the \deltago{} interaction~\cite{Jiang20a}, the \magicint{} interaction~\cite{Hebeler10a}, and the \emarthuis{} interaction~\cite{Arthuis24a}. The many-body operators are represented in a spherical harmonic-oscillator (HO) basis consisting of, at most, 15 major shells, corresponding to $\Xm{e} = \text{max}(2n+l)=14$. Three-nucleon forces are incorporated through the normal-ordered two-body (NO2B) approximation, which has been demonstrated to yield only minor uncertainties in medium-mass nuclei~\cite{Hagen2007,Roth12}. In addition, the three-body model space is restricted by $e_1+e_2+e_3 \leq E_\text{3,max}=24\,$ which was shown to provide converged results for medium-mass nuclei~\cite{Miyagi2022PRC_NO2B}. Calculations are performed for HO frequencies $\hbar\omega = 12$-$16$\,MeV. The NN and 3N matrix elements entering the many-body calculations are generated with the \texttt{NuHamil} code from Ref.~\cite{Miyagi2023EPJA_NuHamil}.
Our primary focus is the study of the isoscalar monopole (IS0) response, whose excitation operator reads
\begin{align}
\label{eq:operator}
    Q(\text{IS}0)&=\sum_{i=1}^Ar_i^2 \,,
\end{align}
where $r_i$ is the radial component of the position of the $i$-th particle in the laboratory frame.
We evaluate its moments according to the procedure described in Sec.~\ref{sec:theory} in line with the analysis of Ref.~\cite{Porro26a}.

\begin{figure*}[t!]
    \centering
    \includegraphics[width=0.9\linewidth]{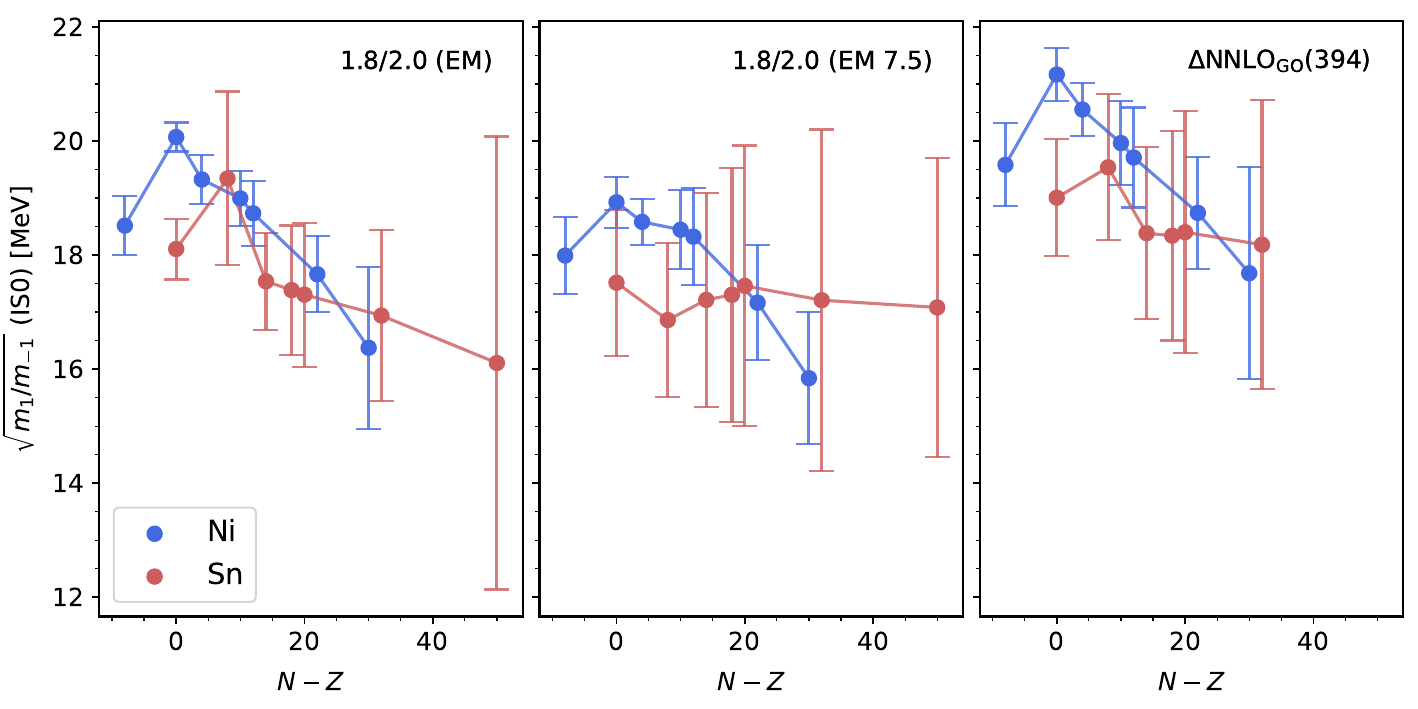}
    \caption{Average excitation energy $\sqrt{m_1/m_{-1}}$ as a function of neutron excess $N-Z$ for the IS0 response in nickel and tin isotopes for the \magicint{} (left panel), \emarthuis{} (central panel), and \deltago{} (right panel) interactions. The central values are averaged over two HO frequencies, $\hbar\omega=12,16$\,MeV, at $\Xm{e}=12$. Error bars are given by the standard deviation of this average value with respect to the four values obtained with $\hbar\omega=12,16$\,MeV and $\Xm{e}=10,12$. Calculations for $^{150}$Sn using the \deltago{} interaction are not reported, as the corresponding IMSRG(2) did not achieve convergence.}
    \label{fig:E1_neutron}
\end{figure*}

\subsection{Moments and average energies}

We begin by presenting the IMSRG(2) results for the first moment $m_1$ of the IS0 response in closed-shell Ni isotopes in Fig.~\ref{fig:m1_Ni}. The values of $m_1$ are shown as a function of the model-space size \Xm{e} for different HO frequencies and the three chiral Hamiltonians considered. In all cases, a clear convergence pattern is observed for lighter isotopes, both with respect to \Xm{e} and $\hbar\omega$. This systematic behavior becomes less pronounced for the heavier isotopes considered ($^{78,86}$Ni). Nevertheless, the residual dependence on the HO basis parameters can still be used to extract an averaged value together with an associated uncertainty estimate.
Overall, the \emarthuis{} and \deltago{} interactions yield very similar predictions, whereas the \magicint{} interaction exhibits a consistent downward shift, producing significantly smaller values of $m_1$. This behavior can be readily interpreted in terms of the monopole energy-weighted sum rule~\cite{Bohigas79a,Lipparini89,Ring1980_ManyBodyBook}, which establishes that the first moment of the isoscalar monopole response is directly proportional to the mean-square nuclear radius. This relation was extensively validated in \emph{ab initio} calculations with chiral interactions in Ref.~\cite{Porro25a}, where only small deviations from the sum rule were observed. As the \magicint{} interaction is known to systematically underestimate nuclear radii~\cite{Simonis:2017dny}, this in turn leads to a significant reduction of the monopole moment $m_1$. The same analysis was carried out for the $m_0$ and $m_{-1}$ moments, as well as for closed-shell tin isotopes, leading to conclusions consistent with those obtained for $m_1$. The only exception is the heavy tin isotopes, whose large uncertainties reflect poor convergence with respect to \Xm{e}; in the most extreme case, $^{150}$Sn, the calculation with the \deltago{} interaction does not converge at all.

Figure~\ref{fig:E1_neutron} shows the average excitation energy $\bar{E}_1(\text{IS}0)$, defined through the ratio of the computed moments $m_1$ and $m_{-1}$, for nickel and tin isotopes as a function of neutron excess $N-Z$ for the three different interactions. The reported values are obtained by averaging over the two HO frequencies $\hbar\omega=12,16$\,MeV at $\Xm{e}=12$, while the associated error bars are given by the standard deviation of this average value with respect to the four results obtained with $\hbar\omega=12,16$\,MeV and $\Xm{e}=10,12$, which captures the model-space uncertainties.
Although the absolute values differ, with the \emarthuis{} interaction yielding the lowest average excitation energies and the \deltago{} interaction the highest, with differences of approximately 2\,MeV, the three interactions exhibit a similar overall dependence on $N-Z$. In nickel isotopes, apart from $^{48}$Ni, which represents a special case due to its neutron-deficient character, the average excitation energy exhibits a monotonically decreasing trend with increasing neutron number, in agreement with phenomenological expectations~\cite{Piekarewicz07a,Li07a,Piekarewicz09a,Li10a,Patel12a,Garg18a}.

The tin isotopes display a notably weaker convergence pattern with respect to the adopted model space, signaled by larger error bars, and the calculations with the \deltago{} interaction fail to converge in the case of $^{150}$Sn calling for calculations in larger model spaces. However, the associated computational cost, particularly for the evaluation of $m_{-1}$, which, being a polarizability, necessitates multiple calculations due to the numerical differentiation with respect to the external perturbation parameter, makes this analysis challenging. 

\begin{figure*}[t!]
    \centering
    \includegraphics[width=0.9\linewidth]{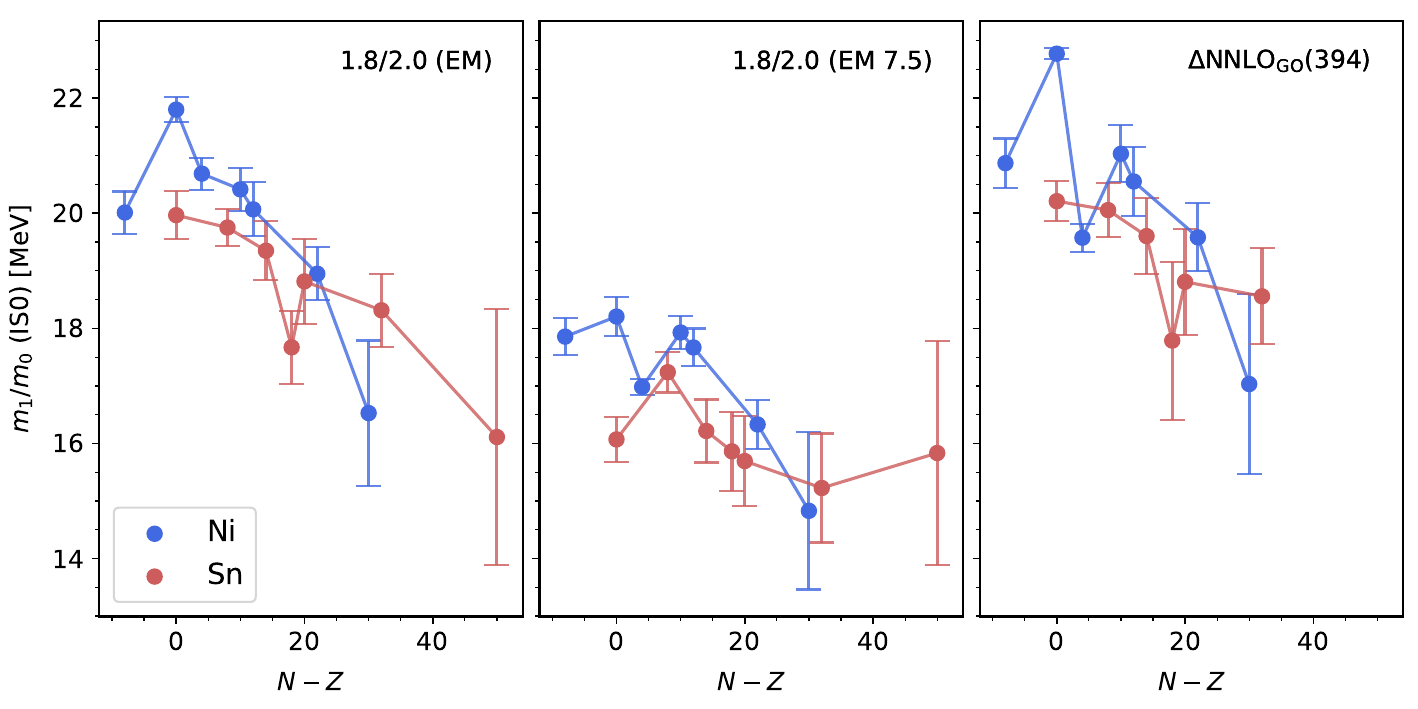}
    \caption{
    Average excitation energy $m_1/m_0$ as a function of neutron excess $N=Z$ for the IS0 response in nickel and tin isotopes for the \magicint{} (left panel), \emarthuis{} (central panel), and \deltago{} (right panel) interactions. The central values are averaged over two HO frequencies, $\hbar\omega=12,16$\,MeV, at $\Xm{e}=14$. Error bars are given by the standard deviation of this average value with respect to the four values obtained with $\hbar\omega=12,16$\,MeV and $\Xm{e}=12,14$. Calculations for $^{150}$Sn using the \deltago{} interaction are not reported, as the corresponding IMSRG(2) did not achieve convergence.
    }
    \label{fig:E0_neutron}
\end{figure*}

A similar analysis is performed for the average excitation energy employing the $m_1$ and $m_0$ moments, shown in Fig.~\ref{fig:E0_neutron}. This average displays much smaller uncertainties when taken at $\Xm{e}=14$, signaling small variations with respect to $\Xm{e}=12$, especially when employing the \emarthuis{} interaction.
Although the average energies $\sqrt{m_1/m_{-1}}$ shown in Fig.~\ref{fig:E1_neutron} are only available up to $\Xm{e}=12$, their close connection to the $m_1/m_0$, which is well converged at $\Xm{e}=14$, indicates that they are also sufficiently converged. We therefore retain the average energies $\sqrt{m_1/m_{-1}}$ of Ni and Sn isotopes in the subsequent incompressibility analysis. The relatively large associated uncertainties allow their contributions to be appropriately weighted and accounted for within a broader systematic study.

\section{Compressibility in finite nuclei}
\label{sec:fit}

A large body of work connects giant monopole resonances to the incompressibility of symmetric nuclear matter; see Refs.~\cite{Blaizot1980,Jennings1980,Garg18a,Roca-Maza18a} for comprehensive reviews. In infinite matter, the incompressibility is defined through the curvature of the energy per particle $E/A$ with respect to the Fermi momentum $k_\text{F}$,
\begin{eqnarray}
\label{eq:comp_inf}
K_{\infty} = k^2_\text{F} \frac{d^2E/A}{dk^2_\text{F}}\Bigg|_{k_\text{F} = k_{\text{F}_0}} \,, 
\end{eqnarray}
where $k_{\text{F}_0}$ denotes the Fermi momentum at the saturation density $n_0$, itself determined by the condition of stationarity,
\begin{equation}
    \frac{dE/A}{dn}\bigg|_{n=n_0}=0\,.
\end{equation}
Equation~\eqref{eq:comp_inf} thus quantifies the stiffness of symmetric nuclear matter under density variations around equilibrium.
To extend this concept to finite nuclei, we introduce an effective incompressibility, where $\zeta$ represents a characteristic length scale of the system. Since the Fermi momentum scales inversely with this length scale ($k_\text{F} \sim \zeta^{-1}\,$), Eq.~\eqref{eq:comp_inf} can be reformulated for finite systems as
\begin{equation}
    K_A=\zeta^2\frac{d^2E/A}{d\zeta^2}\bigg|_{n_0}\,,
\end{equation}
where $n_0$ represents, in the finite nuclear case, the ground-state matter density.
Taking the mean-square nuclear radius $\braket{r^2}$ as the relevant length scale leads to
\begin{equation}
\label{eq:KA_r}
    K_A=4\braket{r^2}^2\frac{d^2E/A}{d\braket{r^2}^2}\bigg|_{n_0}\,.
\end{equation}
This leads to the well-known relation for the finite-nucleus incompressibility~\cite{Roca-Maza18a},
\begin{eqnarray}
\label{eq:KA}
K_A = \frac{m}{\hbar^2} \langle r^2 \rangle E^2_{\mathrm{GMR}}\,, 
\end{eqnarray}
where $m$ is the nucleon mass and $E_\mathrm{GMR}$ denotes the ISGMR energy $\bar{E}_1(\text{IS}0)\equiv\sqrt{m_1/m_{-1}}$. The finite-nucleus incompressibility $K_A$ is related to the nuclear-matter incompressibility $K_\infty$ through a leptodermous expansion analogous to the liquid-drop description of nuclear masses,
\begin{align}
\label{eq:KA_lepto}
K_A &= K_{\text{vol}} + K_{\mathrm{surf}} A^{-1/3} + K_{\mathrm{Coul}} Z^2 A^{-4/3}\\
\nonumber
&\quad+  K_{\mathrm{sym}} \beta^2 \,,
\end{align}
where $\beta\equiv (N-Z)/A$ and $K_{\text{vol}}, K_{\mathrm{surf}}, K_{\mathrm{Coul}}, K_{\mathrm{sym}}$ denote the volume, surface, Coulomb, and symmetry contributions to the incompressibility of a finite $A$-body system~\cite{Blaizot1980}. Here $K_{\text{vol}}$ corresponds to $K_\infty$ when extrapolating to infinite $A$~\cite{Jennings1980}. 

\begin{figure*}[t!]
    \centering
    \includegraphics[width=\columnwidth]{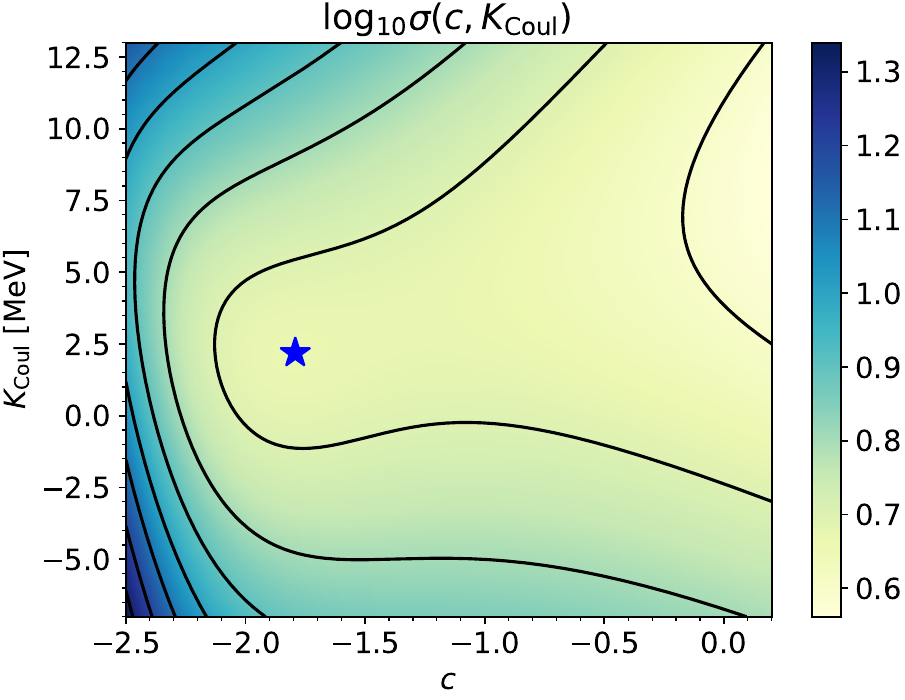}
    \includegraphics[width=\columnwidth]{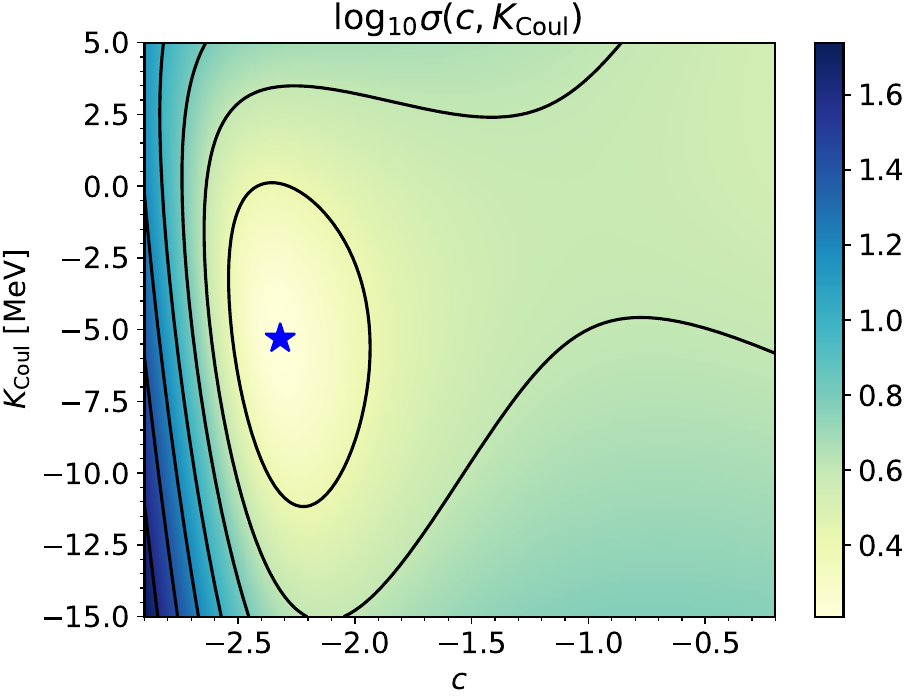}
    \caption{Cost function $\sigma(c,K_\text{Coul})$ from Eq.~\eqref{eq:sigma} for the IMSRG(2) calculations using the \magicint{} (left panel) and \emarthuis{} (right panel) interactions (see text for details). The blue star represents a local minimum in the parameter space.}
    \label{fig:sigma}
\end{figure*}

\subsection{Fitting strategy}

In the following, we study the qualitative behavior of the employed interactions with respect to the parameters entering the leptodermous expansion in Eq.~\eqref{eq:KA_lepto}, thus extending our simplified analysis from Ref.~\cite{Porro26a}. We do not treat the unknown coefficients as fully independent degrees of freedom for two main reasons. First, several of these parameters are known to exhibit linear correlations and interdependencies~\cite{Stone14a}. Second, the limited number of available IMSRG(2) results makes a fully unconstrained fit prone to overfitting. Instead, we adopt a strategy inspired by Ref.~\cite{Stone14a}, which amounts to a profiled determination of the leptodermous coefficients, where nonlinear parameters are fixed at their optimal values prior to the linear extraction.

To this end, Eq.~\eqref{eq:KA_lepto} is reformulated as
\begin{equation}
    \frac{K_A-K_\text{Coul}Z^2A^{-4/3}}{D(A)}=K_\infty+K_\tau\frac{\beta^2}{D(A)}\,,
\end{equation}
where
\begin{equation}
    D(A)\equiv1+cA^{-1/3}
\end{equation}
and $c\equiv K_\text{surf}/K_\infty$, so that the problem is effectively reduced to a linear regression of the form $y=p+qx$, with $p=K_\infty$ and $q=K_\tau$. The extracted fit parameters depend on the chosen values of $c$ (or equivalently $K_\text{surf}$) and $K_\text{Coul}$. The optimal values are obtained by minimizing a cost function $\sigma(c,K_\text{Coul})$, defined as
\begin{equation}
\label{eq:sigma}
    \sigma(c,K_\text{Coul})\equiv\sum_{i=1}^N\frac{\left(y_i^\text{eval}-(p+q x_i)\right)^2}{(\Delta y_i^\text{eval})^2}\,,
\end{equation}
where $y_i^\text{eval}$ denotes the evaluated quantities for a given $(c,K_\text{Coul})$ pair, and $\Delta y_i^\text{eval}$ their associated uncertainties. The former are obtained as the averages at \Xm{e}$=12$ of the $\hbar\omega=12,16$\,MeV results, while the latter are estimated as the standard deviation of $y_i^\text{eval}$ over the four calculations performed at \Xm{e}$=10,12$ and $\hbar\omega=12,16$\,MeV, thereby incorporating model-space uncertainties.

The cost function has the form of a weighted least-squares estimator. The uncertainties obtained from the curvature around the minimum should therefore be interpreted as measures of the localization of the optimum in parameter space rather than rigorous statistical confidence intervals. We avoid referring to the cost function as a $\chi^2$, since the adopted uncertainties are not statistical in nature but are instead estimated from theoretical variations and do not correspond to Gaussian standard deviations.

The two-dimensional maps of $\sigma(c,K_\text{Coul})$ over the explored ranges of $c$ and $K_\text{Coul}$ are shown in Figs.~\ref{fig:sigma} for the \magicint{} and \emarthuis{} interactions, respectively. The corresponding local minima are indicated in each case. Although the cost function formally tends to zero in the limit $c\to\infty$, this behavior is a mathematical artefact and does not correspond to a physically meaningful region of parameter space. In particular, physically relevant values are expected for negative $c$, since the surface contribution reduces the nuclear incompressibility.

\begin{figure*}[t!]
    \centering
    \includegraphics[width=0.9\linewidth]{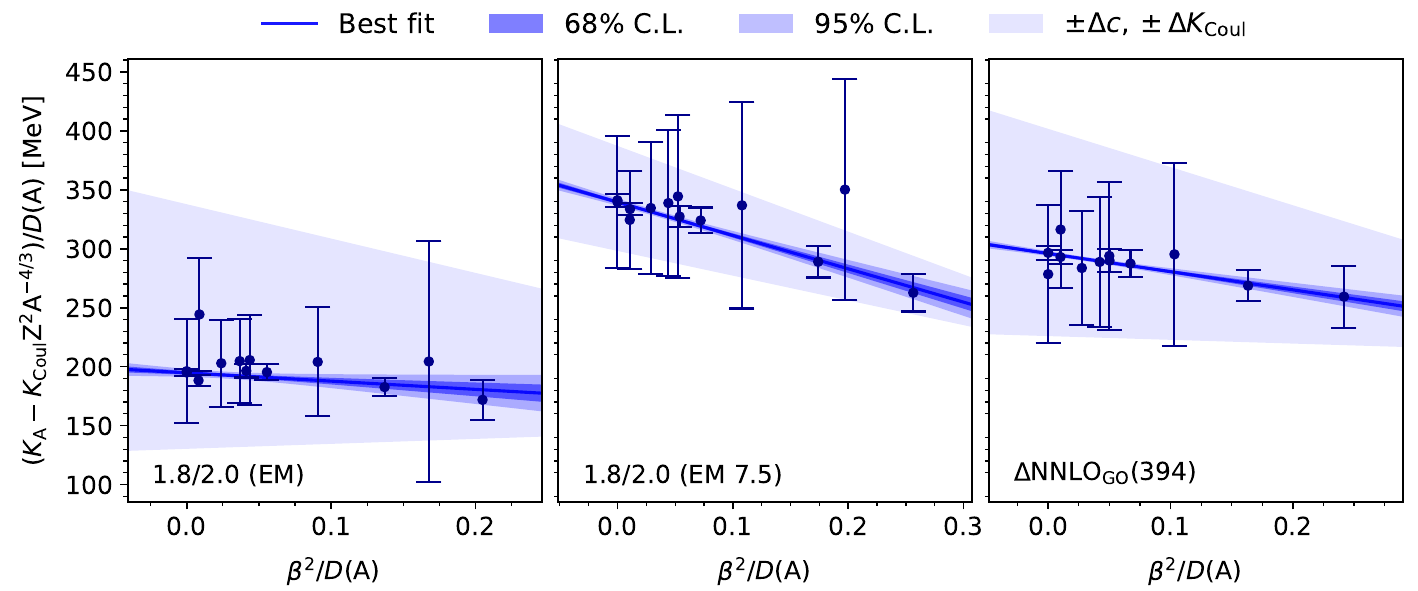}
    \caption{Linear fit for the $(c,K_\text{Coul})$ parameters determined at the local minimum, see values from Table~\ref{tab:sigma_params} including their uncertainties $\Delta c, \Delta K_\text{Coul}$, for the \magicint{}~\cite{Hebeler10a} (left panel), \emarthuis{}~\cite{Arthuis24a} (central panel), and \deltago{}~\cite{Jiang20a} (right panel) interactions. The smaller (68\% and 95\%) uncertainties correspond to the linear fit in which the parameters $c,K_\text{Coul}$ are kept fixed at the local minimum and only the parameters $K_\infty$ and $K_\tau$ are varied within the fitting procedure.}
    \label{fig:fit_final}
\end{figure*}

In Fig.~\ref{fig:sigma}, one observes that the \magicint{} interaction exhibits only a very shallow minimum within the physically relevant region, whereas the \emarthuis{} interaction displays a more well-defined minimum in the physically meaningful region. The \deltago{} interaction displays similar results to the \emarthuis{}.
Although the exact coordinates $(c,K_\text{Coul})$ of the local minimum could, in principle, be determined through a gradient-based minimization procedure, we restrict ourselves here to identifying the minimum on the discrete parameter mesh. We verified that the mesh is sufficiently fine for the fit results to be insensitive to further refinement. The precise location of the minimum is only of limited significance unless meaningful uncertainties can be assigned to it. 
We estimate this uncertainty from the local curvature of the cost function in the full parameter space. Denoting by $\mathbf{z}=(z_1,z_2)$ the set of fit parameters, the cost function is approximated in the vicinity of the minimum as
\begin{equation}
\sigma(\mathbf{z}) \approx \sigma_{\min}
+\frac12 (\mathbf{z}-\mathbf{z}_0)^T \mathbf{H} (\mathbf{z}-\mathbf{z}_0)\,,
\end{equation}
where the Hessian matrix is defined as
\begin{equation}
H_{ij}=
\left.
\frac{\partial^2 \sigma}{\partial z_i \partial z_j}
\right|_{\mathbf{z}=\mathbf{z}_0}\,.
\end{equation}
Within this approximation, the covariance matrix associated with the location of the minimum is taken as the inverse Hessian $\mathbf{C} = \mathbf{H}^{-1}$ and uncertainties on the individual parameters are estimated as $\Delta z_i = \sqrt{C_{ii}}$.
Thus, shallow directions in parameter space correspond to large uncertainties, while strongly constrained directions lead to smaller uncertainties. We stress that this procedure provides only an estimate of the localization of the minimum in parameter space rather than a strict statistical confidence interval.
The obtained values of $c$ and $K_\text{Coul}$ and the relative uncertainties are reported in Table~\ref{tab:sigma_params}. The reported values for $c$ are in the range suggested by Ref.~\cite{Stone14a}.

Among the three interactions considered, only \emarthuis{} yields a negative value of $K_\text{Coul}$, namely $K_\text{Coul}=-5.3(2.3)$~MeV. This result is in good agreement with the values reported in Refs.~\cite{Sagawa07a,Vesely12a}, namely $-5.2(7)$~MeV and $-5.1(4)$~MeV, respectively. A negative Coulomb contribution has a clear physical interpretation: the electrostatic repulsion between protons tends to soften the nucleus, thereby reducing its resistance to compression. Consequently, nuclei with a larger proton content are expected to be slightly more compressible than they would be under the action of the strong interaction alone.
At the same time, we do not want to overemphasize the occurrence of positive values of $K_\text{Coul}$ obtained for the \magicint{} and \deltago{} interactions, given the large uncertainties. Given the limited size and scope of the present \emph{ab initio} results, it is plausible that $K_\text{Coul}$ is partially compensating for deficiencies elsewhere in the fitting procedure. As will be discussed in Sec.~\ref{sec:correlation}, $K_\text{Coul}$ exhibits significant correlations with the other parameters entering the leptodermous expansion, complicating a direct physical interpretation of its fitted value.
The fact that the \emarthuis{} interaction yields a value of $K_\text{Coul}$ consistent with phenomenological determinations indicates a more balanced description of the finite-size contributions entering the leptodermous expansion. We attribute this finding to the optimization strategy, which explicitly incorporates information from nuclear radii (which however is also the case for the \deltago{} interaction). Since $K_A$ depends directly on the nuclear radius and monopole energy (the latter depending itself on the nuclear radius~\cite{Bohigas79a,Ring1980_ManyBodyBook,Porro25a}), an improved description of radii may facilitate a more stable extraction of the leptodermous coefficients. However, given the limited size of the dataset and the strong correlations among fit parameters, this interpretation should be regarded as suggestive rather than conclusive.

\begin{table}[t!]
\caption{Values of the parameters corresponding to the minima of the cost function $\sigma(c,K_\text{Coul})$ for the \magicint{}~\cite{Hebeler10a}, \emarthuis{}~\cite{Arthuis24a}, and \deltago{}~\cite{Jiang20a} interactions. For details regarding the associated uncertainties see text.}
\begin{ruledtabular}
\begin{tabular}{lcc}
& $c$ & {$K_{\text{Coul}}$} [MeV] \\
\hline
\magicint{}  & $-1.8 \pm 0.8$ & $2.2 \pm 2.3$ \\
\emarthuis{} & $-2.3 \pm 0.1$ & $-5.3 \pm 2.3$ \\
\deltago{}   & $-2.2 \pm 0.3$ & $2.3 \pm 3.0$ \\
\end{tabular}
\end{ruledtabular}
\label{tab:sigma_params}
\end{table}

With the optimal values of $(c,K_\text{Coul})$ determined together with their associated uncertainties, the corresponding linear fit is displayed in Fig.~\ref{fig:fit_final} for the three interactions considered. The extracted values of $K_\infty$ and $K_\tau$ are reported in Table~\ref{tab:final_Ks}.
Two different levels of uncertainty are shown in Fig.~\ref{fig:fit_final} and reported in Table~\ref{tab:final_Ks}. The smaller (68\% and 95\%) uncertainties correspond to the linear fit in which the parameters $c,K_\text{Coul}$ are kept fixed at the local minimum and only the parameters $K_\infty$ and $K_\tau$ are varied. The larger uncertainties correspond to variations of $c$ and $K_\text{Coul}$ within their estimated ranges as discussed above. The latter dominates the estimated uncertainties.

\begin{table}[t!]
\caption{Fitted values of $K_\infty$ and $K_\tau$ from Fig.~\ref{fig:fit_final} for the \magicint{}~\cite{Hebeler10a}, \emarthuis{}~\cite{Arthuis24a}, and \deltago{}~\cite{Jiang20a} interactions. For details on the larger and smaller uncertainties see text.}
\begin{ruledtabular}
\begin{tabular}{lcc} 
& {$K_\infty$} [MeV] & {$K_\tau$} [MeV] \\
\hline
\magicint{}  & $195 \,^{+143}_{-65} \pm 2$ & $-70 \,^{+112}_{-221} \pm 30$ \\
\emarthuis{} & $340 \,^{+47}_{-42} \pm 1$ & $-283 \,^{+73}_{-81} \pm 20$ \\
\deltago{}   & $296 \,^{+106}_{-71} \pm 1$ & $-154 \,^{+123}_{-170} \pm 15$ \\
\end{tabular}
\end{ruledtabular}
\label{tab:final_Ks}
\end{table}

The extracted values of $K_\infty$ compare well with nuclear matter calculations based on many-body perturbation theory (MBPT) from Ref.~\cite{Alp25a}. In particular, excluding the results obtained with the \magicint{} interaction, for which the uncertainties are too large to allow even a qualitative assessment, the present values of $K_\infty$ for the \emarthuis{} (\deltago{}) interaction are consistent, within the assigned uncertainties, with the MBPT(2) and MBPT(3) results, namely 270 and 317\,MeV, respectively (250 and 282\,MeV, respectively).

Moreover, the extracted values of $K_\tau$ obtained with the \emarthuis{} and \deltago{} interactions, most notably the former, are consistent with the value $K_\tau=-370\pm120$~MeV deduced from analyses of isotopic transport ratios in medium-energy heavy-ion reactions~\cite{Chen09a}. At the same time, they exhibit some tension with values extracted from measurements of the ISGMR energies in tin isotopes~\cite{Li07a,Li10a}. The latter results, however, do not probe any dependence on either $c$ or $K_\text{Coul}$. As a consequence, the inclusion of such contributions in the analysis of Refs.~\cite{Li07a,Li10a} may affect the corresponding extracted values~\cite{Chen09a}.

\begin{figure}[t!]
    \centering
    \includegraphics[width=\columnwidth]{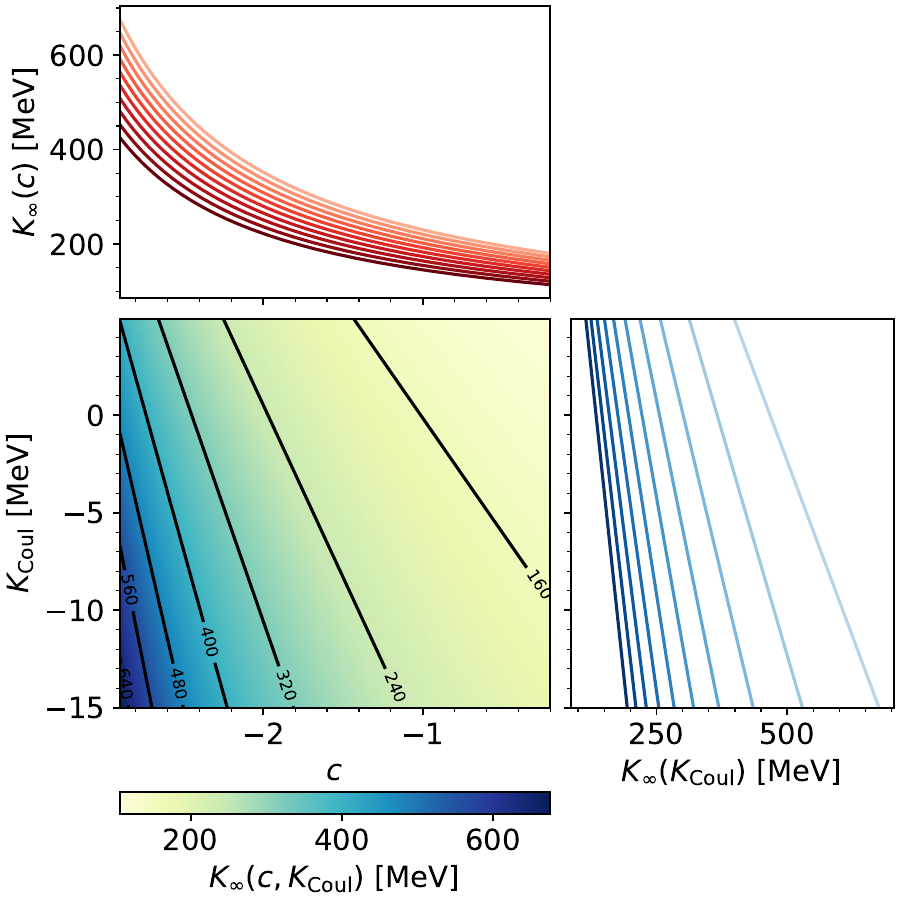}
    \caption{Best fit value of $K_\infty$ as a function of the $c$ and $K_\text{Coul}$ parameters. Results are for the \emarthuis{}~\cite{Arthuis24a} interaction.}
    \label{fig:map_Kinf}
\end{figure}

\begin{figure}[t!]
    \centering
    \includegraphics[width=\columnwidth]{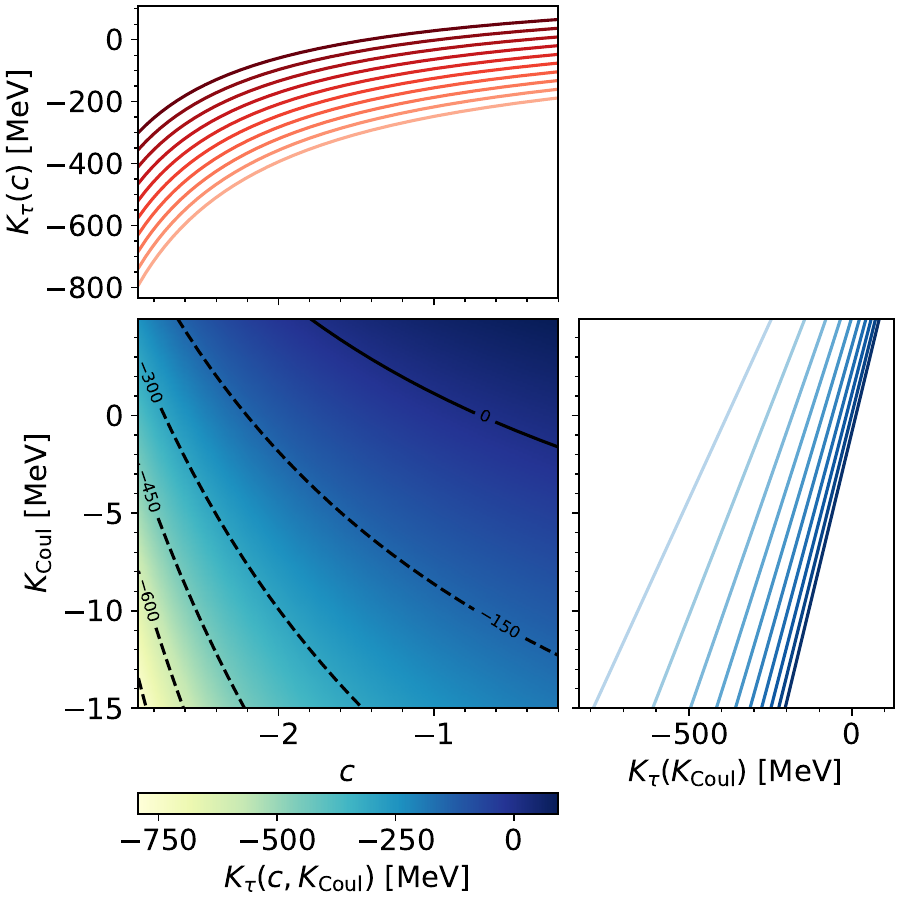}
    \caption{Best fit value of $K_\tau$ as a function of the $c$ and $K_\text{Coul}$ parameters. Results are for the \emarthuis{}~\cite{Arthuis24a} interaction.}
    \label{fig:map_Ktau}
\end{figure}

\subsection{Parameter correlations}
\label{sec:correlation}

Finally, we examine the correlations between selected parameters entering the leptodermous expansion. The results are shown for the \emarthuis{} interaction, although similar qualitative behavior is observed for the other interactions considered in this work.
In Fig.~\ref{fig:map_Kinf} we show the extracted values of $K_\infty$ as a function of the employed values of $c$ and $K_\text{Coul}$. Cuts along both directions are shown in the upper and side panels, in order to illustrate the dependence of $K_\infty$ on the individual parameters. A clear linear correlation between $K_\text{Coul}$ and $K_\infty$ is observed, indicating that the extracted value of $K_\infty$ is largely dictated by the adopted value of $K_\text{Coul}$. Any uncertainty on $K_\text{Coul}$ thus propagates almost directly into $K_\infty$, which limits the benefit of a full multivariate minimization over all parameters of the expansion~\cite{Blaizot1980,Pearson91a,Shlomo93a,Stone14a}. Similarly, Fig.~\ref{fig:map_Ktau} shows evidence of analogous correlations for $K_\tau$. Conversely, both $K_\infty$ and $K_\tau$ exhibit an anticorrelation with the parameter $c$, suggesting a compensating interplay between surface and bulk contributions. This behavior is consistent with a partial degeneracy between these terms within the present \emph{ab initio} results.

\section{Conclusions}
\label{sec:conclusions}

We have investigated the isoscalar monopole response in finite nuclei within the ab initio IMSRG framework. We have particularly focused on its connection to the nuclear incompressibility and the leptodermous expansion. The analysis has been performed using IMSRG(2) calculations, complemented by calculations of the moments of the response function, and benchmarked against available results from nuclear matter studies and phenomenological constraints.
The moments of the response function have been computed for several closed-shell Ni and Sn isotopes, allowing for a systematic extraction of average excitation energies and incompressibility-related quantities as a function of neutron excess. In particular, the first and inverse moments of the monopole response provide access to the finite-nucleus incompressibility $K_A$, which has been employed to constrain the parameters of the leptodermous expansion.

A two-step fitting strategy has been adopted, in which the parameters $c$ and $K_\text{Coul}$ are first determined by minimization of the cost function, followed by a linear extraction of $K_\infty$ and $K_\tau$. This procedure has been shown to provide a stable determination of the dominant bulk parameters at a negligible computational cost. The associated uncertainties have been estimated from the local curvature of the cost function and from variations induced by changes in model-space truncations.
The extracted values of $K_\infty$ are found to be consistent, within uncertainties, with results obtained from recent nuclear matter calculations using the same interactions~\cite{Alp25a}. In contrast, the parameter $K_\tau$ shows a more pronounced sensitivity to the details of the fit and to the chosen interaction, reflecting its weaker constraint from the present results. Nevertheless, for the \emarthuis{} interaction~\cite{Arthuis24a}, the obtained values of $K_\tau$ are compatible with constraints from heavy-ion reaction analyses~\cite{Chen09a}, while showing some tension with extractions based on giant monopole resonance systematics in tin isotopes~\cite{Li07a,Li10a}.

A detailed study of the fit parameters reveals strong correlations among the coefficients of the leptodermous expansion. These originate both from the limited size of the dataset and from the intrinsic structure of the expansion itself over a restricted range of nuclei. As a consequence, the parameters should not be interpreted as fully independent quantities, and their extraction must be understood in terms of correlated combinations constrained by the available data.

Finally, we emphasize that the present analysis provides a consistent framework to connect \emph{ab initio} nuclear structure calculations with phenomenological descriptions of nuclear incompressibility. Future improvements will benefit from extending the results to a wider range of nuclei, reducing theory uncertainties from model-space truncations and approximations in the IMSRG(2) framework, as well as exploring interaction truncation uncertainties. Such developments will be essential to improve the precision and uncertainty estimates of the extracted leptodermous coefficients.

\section*{Acknowledgements}

We thank S.~Bacca and F.~Bonaiti for useful discussions.
The work of A.P. and A.S. was supported by the Deutsche Forschungsgemeinschaft (DFG, German Research Foundation) -- Project-ID 279384907 -- SFB 1245. 
A.T. is supported by the European Research Council (ERC) under the European Union's Horizon Europe research and innovation programme (Grant Agreement No.~101162059).
The authors gratefully acknowledge the Gauss Centre for Supercomputing e.V. (www.gauss-centre.eu) for funding this project by providing computing time on the GCS Supercomputer JUWELS at J\"ulich Supercomputing Centre (JSC).

\bibliographystyle{apsrev4-2}
\bibliography{biblio}

\end{document}